\documentclass[11pt]{article}
\usepackage{tikz}
\usepackage[numbers,sort&compress]{natbib}
\usepackage{xurl}
\usepackage[T1]{fontenc}
\usepackage{lmodern,microtype,amsmath,amssymb,booktabs,xcolor,fancyhdr}
\usepackage[letterpaper,margin=1in,headheight=14pt]{geometry}
\definecolor{ink}{HTML}{183450}
\definecolor{sea}{HTML}{006E69}
\usepackage[colorlinks=true,urlcolor=sea,citecolor=sea,linkcolor=ink]{hyperref}
\hypersetup{pdftitle={What Survives the Proof? How Lean Proof Packaging Changes Premise Retrieval Scores},pdfauthor={Zehao Lin}}
\newcommand{\id}[1]{\texttt{\detokenize{#1}}}

\newcommand{\yes}{\textcolor{sea}{\ensuremath{\blacksquare}}}
\newcommand{\noo}{\textcolor{black!35}{\ensuremath{\cdot}}}
\begin{document}
\thispagestyle{plain}
\begin{center}
{\color{ink}\hrule height 1.2pt}\vspace{13pt}
{\huge\bfseries What Survives the Proof?\par}
\vspace{6pt}
{\Large How Lean Proof Packaging Changes Premise Retrieval Scores\par}
\vspace{12pt}
{\large Zehao Lin\par}
{\small MemTensor (Shanghai) Technology Co., Ltd.\\
\href{mailto:linzh@memtensor.cn}{\texttt{linzh@memtensor.cn}}}
\end{center}
\begin{abstract}
When a Lean proof uses one direction of an equivalence, a dependency extractor may credit the equivalence itself, both directions, or the lemmas behind the chosen direction. How much does that choice matter to a retrieval score? We replace projections with their original component proofs and submit each rewrite to Lean's kernel. In a fixed sample of 1,834 mathlib modules, 2,090 of 2,573 rewritten consumers gain direct theorem references, while 927 lose transitive theorem references beyond the disappearing bundles. Holding rankings fixed, mean Recall@5 falls from 22.64\% to 15.06\% for a statement-based BM25 retriever on 2,093 paired queries. A frozen ReProver reranker on a smaller sample scores 21.56\% and 12.04\% on the same two label conventions. Much of the asymmetry is visible before reranking. We then vary the argument and the final reduction in two separate developments. In a logged proof of Ramanujan's series, six of 25 stage labels change while all other reachable declarations remain fixed. These results motivate reporting sensitivity to accepted proofs alongside retrieval scores and recording search decisions at the time they occur.
\end{abstract}

\section{Introduction}
Suppose a retriever returns the theorem $h:A\leftrightarrow B$ for a goal requiring the forward implication. The author writes $h.\mathrm{mp}$. A benchmark built from direct references awards a hit. Now inline the very proof that the author of $h$ supplied for this implication. The goal, available library, argument and ranked list all stay fixed, yet the hit can disappear. Following every reference transitively creates a different problem. It can award credit for lemmas used exclusively in the reverse implication.

Gauthier and Kaliszyk tracked dependencies of individual conjuncts in HOL4 and tested how the change affected reproving \cite[Secs.~2.2--2.3]{hol}. We study the corresponding measurement problem in Lean~4 \cite{lean}. Our unit of comparison is an existing consumer theorem together with a kernel-checked rewrite. This lets us distinguish the dependencies of an isolated component from those that actually disappear inside a larger proof.

We first measure this difference in mathlib \cite{mathlib} and two project libraries. We then score fixed retrieval lists twice, separating candidate availability from reranking. Finally, we ask how far an auditor can extend the interpretation of a dependency label. An upper-bound proof admits a different argument, and a proof of Ramanujan's series admits several endings. The latter has a timestamped history, so we can compare what the final graph retains with decisions recorded during construction.

\section{One statement, several accepted proofs}
Fix an environment, a goal $g$ and a finite family $\mathcal P_g$ of terms accepted at that type. Within a comparison, fix a declaration graph $G$, an edge depth $d$ and a label vocabulary $V$. Edges point to constants in the type and, for definitions, theorems and opaque declarations, the stored value. We traverse only names in the specified modules. Starting from the type and term of a root $p$, let $L(p)$ be the names reached in one step or by transitive closure, intersected with $V$ \emph{after} traversal. Define
\[
 I=\bigcap_{p\in\mathcal P_g}L(p),\qquad
 U=\bigcup_{p\in\mathcal P_g}L(p),\qquad F=U\setminus I .
\]
For a pair $(p,q)$, the changing set $F$ partitions into removed labels $L(p)\setminus L(q)$ and added labels $L(q)\setminus L(p)$. A larger proof family can shrink $I$ and enlarge $U$. Even a label in $I$ might be avoidable by a proof outside the family.

\begin{center}\small
\begin{tabular}{@{}lll@{}}
\toprule
Intervention & Held fixed & Quantity observed\\
\midrule
Inline a component & Its proof and the consumer type & Direct and transitive labels, recall\\
Replace an argument & Upper-bound statement and imports & Named lemmas in $F$\\
Change a final reduction & Product proof within each pair & Stage and other labels in $F$\\
\bottomrule
\end{tabular}
\end{center}

A history $H=((t_i,W_i,a_i,o_i))_i$ records times, available workspaces, choices and outcomes where observed. It belongs to the construction of one proof. A retrospective variant changes $\mathcal P_g$ while leaving this record fixed. This distinction allows us to test whether a stage label is recoverable without assigning that stage a causal effect on success.

\subsection{Context can absorb a local difference}
For a bundle $h$, let $P$ and $D$ be the transitive labels of the projection and direct component, respectively, with $h$ itself removed from the results. Set $E=P\setminus D$.

\textbf{Proposition 1 (context overlap).}
Suppose $D\subseteq P$. Let $K$ be the closure of the unchanged part of a consumer, with the same bundle-name exclusion. If the two consumer closures are $K\cup P$ and $K\cup D$, then
\[
  (K\cup P)\setminus(K\cup D)=E\setminus K,\qquad
  0\leq |E\setminus K|\leq |E|.
\]
\emph{Proof.} A name on the left lies outside $K$ and $D$ and must therefore belong to $P$. Conversely, a name in $E$ outside $K$ belongs only to the first union. The bounds follow by inclusion. \hfill$\square$

Thus even a large local change can disappear if the rest of the proof already supplies every removed reference. For multiple sites one must take unions before differencing. Adding the local counts can double-count shared names or miss that both sides are needed. Our consumer experiment measures entire rewritten terms directly, including the effects of arguments and repeated calls. It does not assume that every rewrite has a single unchanged context.

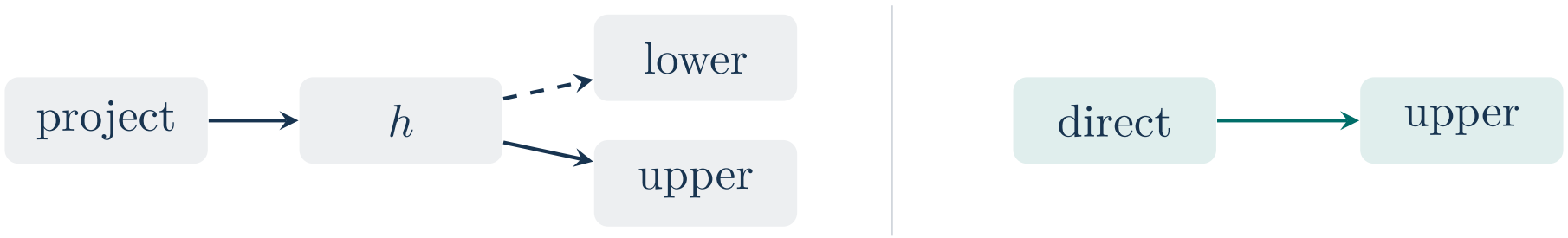
\begin{center}
\begin{tikzpicture}[x=1cm,y=1cm, every node/.style={font=\small},
box/.style={rounded corners=3pt,minimum width=1.55cm,minimum height=.66cm,fill=ink!8,text=ink},
edge/.style={->,>=stealth,draw=ink,thick}]
\node[box] (p) at (0,0) {project};
\node[box] (h) at (2.25,0) {$h$};
\node[box] (l) at (4.5,.48) {lower};
\node[box] (u) at (4.5,-.48) {upper};
\draw[edge] (p)--(h);
\draw[edge] (h)--(u);
\draw[edge,dashed] (h)--(l);
\draw[ink!20] (6,-.88)--(6,.88);
\node[box,fill=sea!12] (q) at (7.7,0) {direct};
\node[box,fill=sea!12] (v) at (10.35,0) {upper};
\draw[edge,sea] (q)--(v);
\end{tikzpicture}
\end{center}
\noindent\small In this schematic graph each component uses one lemma. The direct proof exposes the upper lemma as an immediate reference. Its closure loses the dashed branch unless that branch is reached elsewhere.\normalsize

\section{Finding and checking paired proofs}
\paragraph{Inputs.}
The largest graph comprises 1,834 mathlib modules available as compiled imports in the Lean 4.12.0 environment. We fixed that inventory by availability and matched every source digest against the \href{https://github.com/leanprover-community/mathlib4/tree/809c3fb3b5c8f5d7dace56e200b426187516535a}{v4.12.0 tree}. The graph has 299,172 declarations, including 134,008 theorem entries. Risk contains 490 modules and 4,104 theorem entries from the repeated-feedback study of Lin et al.~\cite[Appendix~E]{retest} on the same toolchain. The self-contained Ramanujan development \cite{piart}, denoted $\pi$, contributes 87 loaded modules and 1,111 theorem entries on Lean 4.32.0-rc1. Each graph initially stops at its own boundary. We also traverse from Risk into the measured mathlib graph.

\paragraph{Eligibility.}
After stripping outer universal binders, we select types headed by \id{And} or \id{Iff}. We match the binders with lambdas, peeling metadata and leading lets, and require a constructor application headed by \id{And.intro} or \id{Iff.intro}. For each side or direction we construct two terms at the same type, one projecting the named theorem and one returning the corresponding constructor argument. For an equivalence the two types are $A\to B$ and $B\to A$ under the original binders.

\paragraph{Consumers.}
We look for a projection node or the corresponding projection constant applied to a named, splittable theorem. We instantiate the component with the original universe and term arguments. A pass replaces matching sites for one constructor kind in the original body, leaving newly inserted terms untouched. We check the whole modified theorem at its original type. The three scans submit $4(3{,}898)+2{,}613=18{,}205$ fresh declarations through \id{addDecl} with \id{--trust=0} and a check for \id{sorry} in submitted bodies. The runs reuse existing imports. Extending the graph for Risk reuses the same checked terms.

\paragraph{Counting convention.}
Structural losses exclude the bundle itself for an isolated side. For a consumer we discount directly disappearing names of splittable bundles of the relevant kind if they also disappear at the depth under study. We report both all declarations and entries classified as theorems by Lean, including generated entries. For retrieval we keep the original targets, including bundle names, and restrict the vocabulary to accessible named theorems.

\section{What survives in context?}
\begin{center}\small
\begin{tabular}{@{}llrrrrr@{}}
\toprule
Library & Kind & Type matches & Split & Sides & Extra decls. & Extra thms.\\
\midrule
mathlib & $\land$ &400&186&372&163&149\\
         & $\leftrightarrow$ &15,593&3,650&7,300&5,473&5,062\\
Risk & $\land$ &197&51&102&47&45\\
     & $\leftrightarrow$ &33&7&14&9&9\\
$\pi$ & $\land$ &10&3&6&1&1\\
     & $\leftrightarrow$ &6&1&2&1&1\\
\bottomrule
\end{tabular}
\end{center}
\noindent Each of the last two columns counts \emph{sides} whose projection reaches at least one additional name. In Risk, the aggregate \id{Threshold.RC2.allResults} joins sixteen claims and contributes the largest conjunction difference there, 2,793 names. Removing both sides changes the all-declaration count from 47/102 to 45/100 and the theorem-entry count from 45/102 to 43/100.

\paragraph{Coverage differs sharply by constructor.}
In mathlib, 50 theorem bodies mention a splittable conjunction, yet none matches our direct projection rule. For example, \id{Perfect.splitting} uses \id{Perfect.closure_nhds_inter} as a whole. By contrast, 8,915 bodies mention a splittable equivalence and 2,573 admit a rewrite. A theorem passed to another function, unpacked through a recursor or hidden behind an alias can escape the matcher. A zero here describes the syntax we could rewrite.

\begin{center}\small
\begin{tabular}{@{}llrrrrr@{}}
\toprule
& & &\multicolumn{2}{c}{Direct gains}&\multicolumn{2}{c}{Closure losses}\\
\cmidrule(lr){4-5}\cmidrule(l){6-7}
Library & Kind & Consumers & All & Thms. & All & Thms.\\
\midrule
mathlib & $\leftrightarrow$ &2,573&2,434&2,090&1,063&927\\
Risk & $\leftrightarrow$ &9&8&7&3&3\\
$\pi$ & $\leftrightarrow$ &1&1&1&0&0\\
Risk & $\land$ &26&23&23&6&5\\
$\pi$ & $\land$ &4&4&4&0&0\\
\bottomrule
\end{tabular}
\end{center}
\noindent Counts refer to whole consumers with a nonempty change in the stated direction. Across these rows no consumer gains a transitive label or loses a direct theorem beyond the discounted names. Among the 30 conjunction consumers, seven lose a direct non-theorem reference. We traced 17 such edges to ten distinct names. For instance, projecting the right inclusion mentions the proposition on the left as an implicit argument, so inlining removes \id{fullSet} from the direct references of \id{theoremG4}.

\paragraph{Across modules.}
The mathlib equivalence rewrites span 705 modules. In Algebra, 417 of 544 consumers gain direct theorem references and 253 lose transitive theorem references. The corresponding counts are 257 and 88 among 286 in Analysis, 235 and 99 among 316 in Data, and 358 and 132 among 440 in Topology. Thus the contrast between edge depths recurs across several subject areas.

\paragraph{Across graph boundaries.}
Allowing traversal from Risk into mathlib raises the number of conjunction sides with extra declarations from 47 to 56 of 102 and the theorem count from 45 to 54. Six of 26 consumers lose extra declarations, but the largest loss grows from 39 to 181. All six now lose theorem entries. The boundary affects magnitude even when the affected consumer count stays fixed.

\subsection{One interface, three outcomes in context}
In the supplement to Lin et al.~\cite{retest}, \id{GInfimum.lean} packages two inclusions in the lemma \id{inclusion},
\[
       \mathcal F_{\rm full}\subseteq\mathcal F_{\rm adaptive}
       \quad\land\quad
       \mathcal F_{\rm adaptive}\subseteq\mathcal F_{\rm closed}.
\]
The first component embeds a full design as an adaptive one. The second supplies a physical feasibility argument. In isolation, the left projection has 64 extra names and the right has 40, in both cases excluding \id{inclusion} itself.

\begin{center}\small
\begin{tabular}{@{}llrrrr@{}}
\toprule
Consumer & Uses & Before & After & Lost wrappers & Other losses\\
\midrule
\id{nonempty_experiment} & Left &388&348&1&39\\
\id{theoremG4} & Right &538&499&1&38\\
\id{bracket} & Both &416&415&1&0\\
\bottomrule
\end{tabular}
\end{center}
In \id{bracket}, the proof feeds the first inclusion's output directly into the second. Splitting the bundle keeps both arguments to this composition. The wrapper alone disappears. In the $\pi$ development, the right side of \id{oddTerm_sum} drops two declarations in isolation, yet none of the four matched consumers loses anything beyond the bundle. These checks illustrate why a label audit should include the surrounding proof.

\section{Scoring the same ranked list twice}
\label{retrieval}
A benchmark designer who treats the original proof as ground truth will reward retrieving a named equivalence. Inlining its forward direction may instead reward several lemmas that are harder to retrieve. We measure this effect by committing to one ranked list per consumer and changing only the reference labels.

\subsection{From consumers to retrieval queries}
\paragraph{Pool and sample.}
We use declaration locations to select 74,844 mathlib theorem entries whose names match an explicit \id{theorem} or \id{lemma} at the source position, excluding private markers and internal names. For each query we allow constants in transitive imports or ending strictly before its start line in the same module. A total of 2,172 of the 2,573 rewritten equivalence consumers satisfy the source filter, spanning 674 modules. We rank all 2,172 and take the first 128 ordered by SHA-256 of the fully qualified name prefixed by \id{1103:} for the neural experiment. This subset spans 115 modules with a median of 19,905 candidates.

\paragraph{Candidate generation.}
We represent a statement by its set of distinct constants in the elaborated type. Each shared constant with document frequency $f$ in a pool of size $N$ contributes a binary-frequency BM25 score \cite{bm25}
\[
 \log\!\frac{N+1}{f+0.5}\;
 \frac{2.2}{1+1.2(0.25+0.75\,\ell/\bar\ell)},
\]
where $\ell$ is the candidate's set size and $\bar\ell$ the pool mean floored at one. We break ties by name and retain the first 16 candidates. The scorer sees neither the reference proof nor its rewrite.

\paragraph{Neural reranking.}
We use the frozen \href{https://huggingface.co/kaiyuy/leandojo-lean4-retriever-byt5-small/tree/ebccee9d0fb1b043db797a7493c30dfde6aa8ce2}{ReProver ByT5-small retriever} \cite{leandojo} to reorder these 16 candidates. We print the closed type as a goal following $\vdash$, and each candidate as a theorem with its name enclosed in \id{<a>} and \id{</a>} followed by its type. We follow the \href{https://github.com/lean-dojo/ReProver/blob/fd6d99c01e8bd8fd8f3fd1de4cd0bc4a7f158eaa/retrieval/model.py}{encoder implementation} for masked mean pooling and cosine scoring. The 256-token limit truncates 478 of 2,106 distinct role-specific inputs. This adaptation gives the model a closed statement and a short candidate list in place of an intermediate tactic state and a full index.

\paragraph{Estimand.}
For each query define $R_k(L)=|\mathrm{top}_k\cap L|/|L|$, where $L$ includes all accessible named labels, even those outside the shortlist. We average $R_k(L(q))-R_k(L(p))$ over queries with both label sets nonempty. We resample query modules with replacement 2,000 times (seed 1103), keeping pairs together and recomputing the query mean. Intervals are the 50th and 1,950th ordered bootstrap values. Pooled hit counts below instead include every query and count each query--label pair once.

\subsection{The score changes without a new ranking}
\begin{center}\small
\begin{tabular}{@{}llrrrrl@{}}
\toprule
Ranker & Depth & Pairs & Original & Inline & Change & 95\% interval\\
\midrule
BM25, full & Direct &2,093 &22.64&15.06&$-7.58$&$[-8.89,-6.31]$\\
BM25, subset & Direct &122 &22.87&14.51&$-8.36$&$[-12.17,-4.73]$\\
ReProver & Direct &122 &21.56&12.04&$-9.52$&$[-13.54,-5.65]$\\
\midrule
BM25, subset & Closure &125&1.96&1.76&$-0.20$&$[-1.03,0.45]$\\
ReProver & Closure &125&2.26&1.87&$-0.39$&$[-1.60,0.45]$\\
\bottomrule
\end{tabular}
\end{center}
\noindent Scores are macro Recall@5 in percent, with changes in percentage points calculated before rounding. Direct pairs cover 659 modules in the full run and 109 in the subset. Closure pairs cover 112. Of the 122 direct neural scores, 42 decrease, eight increase and 72 stay fixed. Of the 2,093 direct BM25 scores, 666 decrease and 232 increase. Closure recall starts much lower, with 117,408 original query--label pairs competing for only 640 top-five positions across the 128 queries.

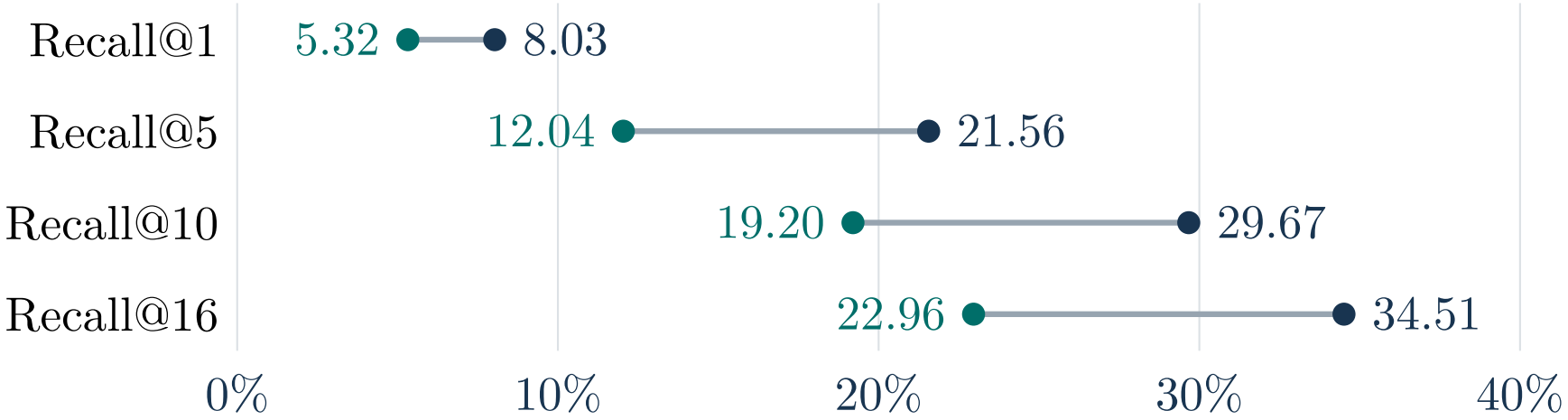
\begin{figure}[ht]
\centering
\begin{tikzpicture}[x=.235cm,y=.67cm,font=\small]
\foreach \x in {0,10,20,30,40} {
 \draw[ink!15] (\x,0.6)--(\x,4.4);
 \node[below,text=ink] at (\x,.55){\x\%};}
\foreach \k/\y/\a/\b in {1/4/8.03/5.32,5/3/21.56/12.04,10/2/29.67/19.20,16/1/34.51/22.96}{
 \node[left] at (0,\y){Recall@\k};
 \draw[ink!45,line width=1.2pt] (\b,\y)--(\a,\y);
 \fill[sea] (\b,\y) circle(2.4pt);
 \fill[ink] (\a,\y) circle(2.4pt);
 \node[left=2pt,text=sea] at (\b,\y){\b};
 \node[right=2pt,text=ink] at (\a,\y){\a};}
\end{tikzpicture}
\caption{One ReProver ranking, scored against the \textcolor{ink}{original} (right) and \textcolor{sea}{inlined} (left) direct labels for 122 paired queries. At 16 both rankers return the entire shortlist, so the remaining gap arises before neural reranking.}
\label{curve}
\end{figure}

\subsection{Where the missing hits go}
\begin{center}\small
\begin{tabular}{@{}lrrrr@{}}
\toprule
Direct label group & Total & In top 16 & BM25 top 5 & ReProver top 5\\
\midrule
Stable $I$ &574&98&61&56\\
Removed &124&45&28&31\\
Added &245&28&17&14\\
Changing $F$ &369&73&45&45\\
\bottomrule
\end{tabular}
\end{center}
\noindent The last row combines the preceding two. Pooled neural Recall@5 is actually \emph{higher} for changing labels ($45/369=12.20\%$) than for stable labels ($56/574=9.76\%$). Aggregating the two directions obscures the mechanism. Every removed direct label in this sample is a bundle. A quarter of these labels are hits ($31/124$), compared with $14/245=5.71\%$ of the newly exposed labels. Already at candidate generation, 36.29\% of removed labels make the shortlist compared with 11.43\% of added labels. Among those shortlisted, ReProver places $31/45$ and $14/28$ in the first five.

We can also decompose the macro result on the 113 queries with a nonempty intersection. Using the same ranking throughout, the mean goes from 17.97\% on the original labels to 14.97\% on $I$, then to 11.69\% after admitting the added labels. The two paired changes are $-3.00$ and $-3.28$ points. This calculation uses a stricter denominator than the 122-pair comparison. It illustrates why a benchmark that merely deletes wrapper names can still disagree with evaluation on inlined proofs.

\paragraph{Two queries.}
For \id{IsCoprime.isUnit_of_dvd}, rank three is \id{isCoprime_self}. This is the only hit among two original labels. Inlining removes it and exposes two lemmas outside the shortlist, leaving zero hits among three labels. For \id{Real.neg_sqrt_le_of_sq_le}, rank two is \id{Real.abs_le_sqrt}. Inlining makes that result a hit and raises recall from zero to one half.

\section{A controlled change of mathematical argument}
Lin et al.~\cite[Theorem~3.6]{retest} show that with $n\geq1$ observations per arm and worst-case expected training budget $C\geq0$, the two-arm minimax regret has order $(n+C/\sqrt n)^{-1/2}$. We selected this case after inspecting the proofs. Our target is the explicit upper bound in \id{ArmsMinimax.lean}, lines 46--49 of the v1 supplement,
\[
   V(n,C)\leq 270000000\,\frac{1}{\sqrt{n+C/\sqrt n}}.
\]
The constant comes from the Lean statement of \id{theorem36}. Its first component gives the matching lower bound. We compile four proofs with identical imports. Lean confirms that all four elaborated types agree and the first two bodies coincide.

\begin{center}\small
\begin{tabular}{@{}lrrr@{}}
\toprule
Proof of the upper bound & Named results & All declarations & Modules\\
\midrule
Project \id{theorem36} &242&556&51\\
Repeat with \id{by exact} &242&556&51\\
Project \id{explicit} &239&553&51\\
Prove feasibility directly &192&426&44\\
\bottomrule
\end{tabular}
\end{center}
\noindent The named column includes only theorem or lemma declarations whose name and keyword can be verified at the source location. The all-declarations column retains generated declarations and definitions. Module counts refer to reachable names, not imported files. As in retrieval, the source filter isolates names that an author can cite. Here we count the full local closure without a candidate pool.

\paragraph{The three-name difference.}
Suppressing parameters, the body of \id{theorem36} is
\[
\langle(\id{scale_lower}).\id{trans}\ (\id{explicit}).1,\quad
       (\id{explicit}).2\rangle .
\]
Selecting the upper bound directly from \id{explicit} removes precisely \id{theorem36}, \id{scale_lower} and \id{size}. The last two belong to the conversion of the lower bound. The automatic component scan independently finds the same two names after discounting the wrapper. This example overlaps that scan.

\paragraph{A different route to the infimum.}
The fourth proof shows that zero is a lower bound for the achievable risks. It evaluates the guarantee at a point mass and uses nonnegative observation probabilities and regret. The same fixed design and the same \id{attainable} result then bound the infimum from above. Compared with the first proof, 51 named results leave and one enters, \id{regret_nn}. The net decrease of 50 hides 52 changed labels. Their union contains 243 names.

Hence $|I|=191$ and $|F|=52$ for the first and fourth named sets. The single new name identifies the argument that now establishes boundedness. Unlike the component substitutions, this change lets the proof supply a different reason for the bound.
\section{Changing the last step of a logged proof}\label{history}
The same audit can test a different use of references. Suppose an agent states several sufficient conditions for a goal, then proves one of them. A researcher might use reachability from the final proof to decide which intermediate stages to reward. We can test whether this assignment survives a change to the ending while the recorded search stays fixed.

Our case is the historical proof of Ramanujan's $1/\pi$ series \cite[Eq.~(44)]{ramanujan}. The log contains 224 entries spanning 12:07:19 to 13:40:17 on 18 December 2026 (UTC+8). All Lean files in each of eight saved snapshots survive byte-for-byte in the last one. A file-level label cannot distinguish the routes. We therefore work with a vocabulary $S$ of 25 intermediate sufficient-condition theorems whose conclusions are syntactically the target \id{Formula} after removing outer binders. Appendix~\ref{archive} gives the extraction and verification details.

With the original proof and eight checked variants we compute transitive labels on the historical project graph, removing the nine root names. For a pair let $d_S=|F\cap S|$ and $d_O=|F\setminus S|$ using all reachable declarations. The second quantity tests whether anything outside the stage vocabulary changes.

All variants import the same modules. Within each pair they share an established proof of the required product identity. The syntax control spells the same application once as a term and once using \id{apply} and \id{exact}. The other comparisons use different sufficient-condition theorems. The pair names below are the exact declaration suffixes in \id{Routes.lean}.

\begin{center}\small
\begin{tabular}{@{}llrrr@{}}
\toprule
Left & Right & $d_S$ & $d_O$ & $d_S/25$\\
\midrule
\id{direct} & \id{control} &0&0&0\%\\
\id{viaAxis} & \id{viaAxisProduct} &1&0&4\%\\
\id{direct} & \id{viaDisc} &3&0&12\%\\
\id{directFull} & \id{viaFull} &6&0&24\%\\
\bottomrule
\end{tabular}
\end{center}

\noindent The last comparison uses the same full-interval product proof twice. One route combines it with inversion and calls the modular-equation reduction. The other passes through a chain of polynomial, weight-four, differential-system, Euler, Lambert, and product reductions. All six are additional stage references. The underlying inversion theorem is already needed elsewhere in the common construction. The equality $d_O=0$ is measured on the entire reachable set, and need not hold for the final application considered in isolation.

Across all nine roots, $|I\cap S|=7$ and $|U\cap S|=25$. The original proof and the longer full-interval variant each reach 13 stages but disagree on twelve. The strongest matched comparison changes six stage labels with $d_O=0$.

The log explains why this matters. At 13:16:46 a reduction requiring control of all positive derivatives had compiled. A first integral recorded at 13:18:50 led instead to local uniqueness at 13:21:54. After discovery, that uniqueness result could itself be used to satisfy the older reduction. The checked variant J in Figure~\ref{matrix} achieves precisely this. A positive label for the older stage can therefore be manufactured using knowledge acquired after it was bypassed. Appendix~\ref{decisions} compares the timing of this decision with two other reversals.

\section{Related work}

\paragraph{Which proof supplies the premises?}
Gauthier and Kaliszyk \cite[Table~3]{hol} found that finer conjunct tracking in HOL4 helped Z3 but did not improve every prover. Alama, Mamane and Urban \cite{alama} compare dependency extraction in Coq and Mizar. Alama et al.~\cite{premises} train selectors on minimized dependencies, while Kuehlwein and Urban \cite{multiple} vary human and automated training proofs and measure problems solved. We vary the evaluation proof while holding model outputs fixed.

\paragraph{Retrieval in Lean.}
Premise suggestions \cite{mllean}, LeanDojo's annotations \cite{leandojo} and interactive assistants \cite{copilot} connect formal states to library results. Graph methods relate states and premises \cite{learngraph} or encode typed declaration and file edges \cite[Sec.~3.1]{daps}. Our measurements concern statement-level references, which can differ from the premises annotated at a particular tactic state.

\paragraph{Supervision during search.}
Intermediate feedback can come from step judgments \cite{lightman}, changes in a policy's success probability \cite{progress} or tactic elaboration \cite{leanprocess}. FormalRewardBench \cite{formal} pairs correct proofs with error-injected variants. Our comparisons isolate label changes within a family of accepted proofs.

\section{Scope and implications}
\paragraph{Sampling.}
Availability of compiled modules, constructor syntax, source locations and nonempty labels progressively narrow the population. The module intervals describe variation within this selection. A shared imported lemma can still correlate different modules. General structures with dependent fields, indirect eliminators and paths outside the recorded libraries remain unmeasured. The two project libraries share development practices, and the historical analysis covers one successful session with incomplete snapshots.

\paragraph{What the evaluation identifies.}
Changing the reference proof changes the score assigned to a fixed list. The experiment cannot tell which convention trains a better selector, how often these goals can be reproved, or how often the frozen model encountered related material in training. To compare search utility, one could freeze the workspace before each decision, vary the offered lemma or route under the same policy and budget, and measure verified completion. The graph and the log supply candidate interventions for such a study.

\paragraph{Conclusion.}
An equivalence can carry a disproportionate share of retrieval credit. To audit a benchmark, score a fixed list on several accepted proofs and report candidate coverage separately for added and removed labels. For search credit, record the options available before a decision. The final proof can change how a stage is labeled long after the decision itself.

\clearpage
\appendix
\section{Historical case and stage matrix}\label{archive}
\subsection{Statement and verification boundary}
Our target is the factorial form of Ramanujan's series~\cite[Eq.~(44)]{ramanujan},
\begin{equation}
\frac{1}{\pi}=\frac{2\sqrt{2}}{9801}\sum_{n=0}^{\infty}
\frac{(4n)!\,(1103+26390n)}{(n!)^4\,396^{4n}} .
\label{eq:pi}
\end{equation}
Guillera uses modular polynomials \cite{guillera}. A second proof uses hypergeometric series and lattice sums \cite{ern}. We examine the formalization and trajectory archived with the original software release \cite{piart}.

The Lean target \id{Formula} uses \id{HasSum} with sum $9801/(2\sqrt2)\cdot\pi^{-1}$. The file \id{AuditFinal.lean} spells out the factorial expression and accepts the original theorem directly. This check matters because the totalized sum operator alone does not express convergence. In the historical audit the original theorem, textbook corollary, explicit statement and eight experimental roots report only \id{propext}, \id{Classical.choice}, and \id{Quot.sound}.

The proof reduces the series to hypergeometric values and derivatives via a Clausen identity and a quadratic transformation. A period relation connects these to an inversion identity and a degree-29 modular equation. The latter is established by matching a local analytic branch to a product using uniqueness of a differential system. Analytic continuation then gives the required domain. The historical construction uses an external Clausen source pinned by commit and digest \cite{clausen}. A Weber coefficient table \cite{weber} guides the polynomial choice. Lean checks the required identities for the explicit polynomial. The historical derivation from the coefficient table is outside that claim.

\paragraph{Snapshots.}
The agent edited the formalization, ran Lean and auxiliary computations, and recorded choices and reversals at the author's request. The first two rounds precede detailed logging. Entries can combine several edits, and builds sometimes run concurrently.
\begin{center}
\small
\begin{tabular}{@{}lrrrrrrrr@{}}
\toprule
Snapshot & 1&2&3&4&5&6&7&8\\
\midrule
Last log entry (HH:MM)&12:36&12:53&13:05&13:13&13:16&13:19&13:28&13:40\\
Lean files&27&39&52&62&66&69&77&86\\
Byte-identical in final&27&39&52&62&66&69&77&86\\
Distinct audited names&49&65&89&106&111&119&135&144\\
\bottomrule
\end{tabular}
\end{center}
\noindent Every archived Lean file persists under its original path with identical bytes. The snapshots omit edits made and reverted between saves. 

\subsection{Stage selection and graph boundary}
A \emph{stage} is an original project theorem other than the root whose type ends in the constant \id{RamanujanPi.Formula} after removing all outer dependent function binders, including implications. We test the syntax of the elaborated type without unfolding definitions. The rule yields 25 declarations, all independently listed in the final audit. Their names happen to start with \id{of_}. We do not use names to select them. The rule excludes statements that are merely equivalent to the target, and it misses many useful lemmas.

The historical graph in Lean 4.32.0-rc1 contains 1,513 declarations and 5,145 distinct edges within the project, the compiled Clausen module and the experimental roots.
The original root reaches 13 stages. For nine of the 12 omitted stages, another theorem in the same module is reached, after excluding names containing \id{._} or \id{.eq_}. For example, the inversion proof invokes \id{flux_of_euler} while bypassing \id{of_euler_product}. Module-level reuse alone cannot determine the role of the earlier reduction.

\begin{figure}[ht]
\centering
\small
\setlength{\tabcolsep}{6pt}
\begin{tabular}{@{}l*{9}{c}@{}}
\toprule
Stage (prefix \id{of_} omitted)& O&D&C&B&A&A$'$&F&F$'$&J\\
\midrule
First seven stages (each)&\yes&\yes&\yes&\yes&\yes&\yes&\yes&\yes&\yes\\
\midrule
\id{products}&\noo&\noo&\noo&\noo&\noo&\noo&\noo&\yes&\noo\\
\id{lambert_product}&\noo&\noo&\noo&\noo&\noo&\noo&\noo&\yes&\noo\\
\id{euler_product}&\noo&\noo&\noo&\noo&\noo&\noo&\noo&\yes&\noo\\
\id{system_product}&\noo&\noo&\noo&\noo&\noo&\noo&\noo&\yes&\noo\\
\id{weight_four_product}&\noo&\noo&\noo&\noo&\noo&\noo&\noo&\yes&\noo\\
\id{poly_product}&\noo&\noo&\noo&\noo&\noo&\noo&\noo&\yes&\noo\\
\id{poly_half}&\noo&\noo&\noo&\yes&\yes&\yes&\noo&\noo&\noo\\
\id{axis_half}&\noo&\noo&\noo&\noo&\yes&\yes&\noo&\noo&\noo\\
\id{axis_product}&\noo&\noo&\noo&\noo&\noo&\yes&\noo&\noo&\noo\\
\id{disc_half}&\noo&\noo&\noo&\yes&\noo&\noo&\noo&\noo&\noo\\
\id{half_product}&\yes&\yes&\yes&\noo&\noo&\noo&\noo&\noo&\yes\\
\id{weber_product}&\yes&\noo&\noo&\noo&\noo&\noo&\noo&\noo&\yes\\
\id{local_weber}&\yes&\noo&\noo&\noo&\noo&\noo&\noo&\noo&\yes\\
\id{regular29}&\noo&\noo&\noo&\noo&\noo&\noo&\noo&\noo&\yes\\
\id{positive_derivatives}&\noo&\noo&\noo&\noo&\noo&\noo&\noo&\noo&\yes\\
\id{curve_solution}&\yes&\noo&\noo&\noo&\noo&\noo&\noo&\noo&\noo\\
\id{branch_equation}&\yes&\noo&\noo&\noo&\noo&\noo&\noo&\noo&\noo\\
\id{polynomial_goal}&\yes&\noo&\noo&\noo&\noo&\noo&\noo&\noo&\noo\\
\midrule
Total&13&8&8&9&9&10&7&13&12\\
\bottomrule
\end{tabular}
\caption{Reachable stages (\yes) by proof. O is the original. D, C, and B are direct, control, and viaDisc. A and A$'$ use axis identities. F and F$'$ use the full interval. J uses analytic order. The first seven reductions, from periods through the modular equation, occur in all nine proofs. The remaining rows are individual stage names.}
\label{matrix}\end{figure}

\noindent The union across the nine roots covers all 25 stages. The intersection contains seven. The original and F$'$ each reach 13 stages but disagree on 12 labels. Counting reached theorems alone loses the difference. Variant J derives vanishing of a regularized analytic germ from the local curve equation and invokes the earlier derivative reduction. Five of the 36 pairs have $d_O=0$, including the syntax control and the comparison of \id{viaDisc} with \id{control} that duplicates the three changes in the direct comparison.
\clearpage
\section{Decisions in the search record}\label{decisions}
The following times refer to entries in \id{DECISIONS.md}, in UTC+8.
\paragraph{Choosing a denominator.}
At 13:03:32 the agent proposed showing $G(1+U^{12})/L^2$ constant. Nine seconds later it recorded a residual $G/L$ term in the logarithmic derivative and withdrew the proposal. Two quantities, $GU^{12}$ and $L^2-G$, instead obey the same linear differential equation. Either quotient suggests a path to equality. At 13:04:00 the agent chose $L^2-G$ as denominator. An existing series expression makes its positivity accessible by termwise comparison. The proof in \id{DeltaRatio.lean} explicitly uses this fact to discharge a nonzero obligation. Inversion passed at 13:10:20. An experiment on this choice should fix the available lemma set and measure the obligations left by the two orientations.

\paragraph{Changing a verified reduction.}
At 13:16:46 the analytic-order reduction had compiled. Establishing its premise would require controlling all positive derivatives. At 13:18:50 the log records a first integral for a reparametrized system. With $D=q\,d/dq$ and $r>0$, the equations
\[
Dr=rw,\qquad Dw=w^2/2
\quad\Longrightarrow\quad
D(w/\sqrt r)=0
\]
make the boundary limits $r\to29$ and $w\to0$ sufficient to force $w=0$ and then $r=29$ locally. The local uniqueness theorem passed at 13:21:54. The experiment in column J of Figure~\ref{matrix} shows how the two approaches can be composed after discovery.

\paragraph{Making a certificate checkable.}
At 13:25:01 an external exact calculation confirmed a factorization $R=BQ$ with 2,557, 34, and 1,984 nonzero terms in $R,B,Q$ respectively. To check the identity in Lean, the proof bounds degrees and coefficient mass so that a packed integer equality implies the polynomial identity. A large single-power probe was stopped. The agent used staged powers and then grouped the quotient by blocks of exponents after a recursion-depth failure at 13:34:08. Kernel evaluation passed at 13:34:43 and the unconditional root at 13:35:49. The 648-second interval from external verification to the root includes concurrent work. A controlled experiment could hold the polynomial fixed and vary expression layout.

\section{Reproduction notes}
Run \id{sh verify.sh} to recompute labels, recall and intervals from archived graphs and rankings under \id{public/}. The optional graph rebuild uses C++17. Fresh Lean checks require compiled imports. The historical comparisons use the saved graph. The 490 Risk files match the \href{https://arxiv.org/src/2612.27957v1/anc/supplementary.zip}{v1 supplement} to Lin et al.~\cite{retest} byte for byte. Run \id{python3 verify_sources.py supplementary.zip} to check the archive, source digests and upper-bound location.

\paragraph{Assistance.} OpenAI Codex assisted extensively with formalization, decision logging, generation of checked variants, data analysis and writing. The author is responsible for the analysis and interpretation.
\clearpage
\begingroup
\small
\setlength{\bibsep}{12pt}
\clubpenalty=10000
\widowpenalty=10000
\raggedright
\setlength{\emergencystretch}{2em}
\urlstyle{same}
\providecommand{\doi}[1]{\mbox{\href{https://doi.org/#1}{doi:\nolinkurl{#1}}}}
\bibliographystyle{unsrtnat}
\bibliography{references}

@inproceedings{hol,
  author = {Gauthier, Thibault and Kaliszyk, Cezary},
  title = {{Premise Selection and External Provers for HOL4}},
  booktitle = {Proceedings of the 2015 Conference on Certified Programs and Proofs},
  pages = {49--57},
  publisher = {ACM},
  year = {2015},
  doi = {10.1145/2676724.2693173},
}

@inproceedings{lean,
  author = {{de Moura}, Leonardo and Ullrich, Sebastian},
  title = {{The Lean 4 Theorem Prover and Programming Language}},
  booktitle = {Automated Deduction -- CADE 28},
  series = {Lecture Notes in Computer Science},
  volume = {12699},
  pages = {625--635},
  publisher = {Springer International Publishing},
  year = {2021},
  doi = {10.1007/978-3-030-79876-5_37},
}

@inproceedings{mathlib,
  author = {{The mathlib Community}},
  title = {{The Lean Mathematical Library}},
  booktitle = {Proceedings of the 9th ACM SIGPLAN International Conference on Certified Programs and Proofs},
  pages = {367--381},
  publisher = {ACM},
  year = {2020},
  doi = {10.1145/3372885.3373824},
}

@misc{piart,
  author = {Lin, Zehao},
  title = {{Ramanujan's 1103 series in Lean 4}},
  year = {2026},
  howpublished = {Software and trajectory archive},
  note = {\href{https://github.com/glin93/ramanujan-pi-lean/tree/c37fdb6e5201aecfaa9986417c391f6c8d1fea44}{Historical release c37fdb6} and \href{https://github.com/glin93/ramanujan-pi-lean/tree/fa1d842c4c95cacba776d3727981616c9ea8acaa}{self-contained revision fa1d842}},
}

@misc{retest,
  title = {{How Deep Should We Retest? A Precision Phase Transition in Learning from Repeated Feedback}},
  author = {Zehao Lin and Erenkai Zhu and Xixuan Hao and Chenxu Du and Qishuai Wen and Yihang Sun and Linyun Liu and Tianxiao Xu and Chunyu Li and Helan Hu and Juncheng Zhang and Zhenkai Ding and Bo Tang and Zhiyu Li and Shaobo Cui and Feiyu Xiong},
  year = {2026},
  eprint = {2612.27957v1},
  archivePrefix = {arXiv},
  primaryClass = {cs.LG},
  url = {https://arxiv.org/abs/2612.27957v1},
  howpublished = {arXiv:2612.27957v1},
  note = {\href{https://arxiv.org/src/2612.27957v1/anc/supplementary.zip}{Lean supplement}},
}

@article{ramanujan,
  author = {Ramanujan, S.},
  title = {{Modular equations and approximations to $\pi$}},
  journal = {Quarterly Journal of Mathematics},
  volume = {45},
  pages = {350--372},
  year = {1914},
  url = {https://ramanujan.sirinudi.org/Volumes/published/ram06.pdf},
}

@article{guillera,
  author = {Guillera, Jes{\'u}s},
  title = {{The fastest series for $1/\pi$ due to Ramanujan: proofs from modular polynomials}},
  journal = {The Ramanujan Journal},
  volume = {68},
  number = {2},
  note = {Article 35},
  year = {2025},
  doi = {10.1007/s11139-025-01178-4},
}

@misc{ern,
  title = {{A Proof of Ramanujan's Classic $\pi$ Formula}},
  author = {Thang Pang Ern and Devandhira Wijaya Wangsa},
  year = {2026},
  eprint = {2411.15803v4},
  archivePrefix = {arXiv},
  primaryClass = {math.NT},
  url = {https://arxiv.org/abs/2411.15803v4},
  howpublished = {arXiv:2411.15803v4},
}

@misc{clausen,
  author = {{ldct}},
  title = {{Clausen.lean}},
  year = {2026},
  howpublished = {lean-eval-chudnovsky},
  note = {\href{https://github.com/ldct/lean-eval-chudnovsky/blob/4a7505195632d378c8b5cb888864b344621e1d4d/Submission/Pi/Clausen.lean}{Revision 4a7505195632}},
}

@misc{weber,
  author = {Sutherland, Andrew V.},
  title = {{Modular polynomials for Weber's $f$-function}},
  howpublished = {MIT},
  year = {n.d.},
  note = {\href{https://math.mit.edu/~drew/webermodpoly/phi1_29.new}{Coefficient file for $\ell=29$}},
}

@inproceedings{alama,
  author = {Alama, Jesse and Mamane, Lionel and Urban, Josef},
  title = {{Dependencies in Formal Mathematics: Applications and Extraction for Coq and Mizar}},
  booktitle = {Intelligent Computer Mathematics},
  series = {Lecture Notes in Computer Science},
  volume = {7362},
  pages = {1--16},
  publisher = {Springer Berlin Heidelberg},
  year = {2012},
  doi = {10.1007/978-3-642-31374-5_1},
}

@article{premises,
  author = {Alama, Jesse and Heskes, Tom and K{\"u}hlwein, Daniel and Tsivtsivadze, Evgeni and Urban, Josef},
  title = {{Premise Selection for Mathematics by Corpus Analysis and Kernel Methods}},
  journal = {Journal of Automated Reasoning},
  volume = {52},
  number = {2},
  pages = {191--213},
  year = {2014},
  doi = {10.1007/s10817-013-9286-5},
}

@inproceedings{multiple,
  author = {Daniel Kuehlwein and Josef Urban},
  title = {{Learning from Multiple Proofs: First Experiments}},
  booktitle = {PAAR-2012. Third Workshop on Practical Aspects of Automated Reasoning},
  editor = {Pascal Fontaine and Renate A. Schmidt and Stephan Schulz},
  volume = {21},
  series = {EPiC Series in Computing},
  publisher = {EasyChair},
  year = {2013},
  pages = {82--94},
  doi = {10.29007/nb2g},
}

@inproceedings{mllean,
  author = {Piotrowski, Bartosz and Fern{\'a}ndez Mir, Ramon and Ayers, Edward},
  title = {{Machine-Learned Premise Selection for Lean}},
  booktitle = {Automated Reasoning with Analytic Tableaux and Related Methods},
  series = {Lecture Notes in Computer Science},
  volume = {14278},
  pages = {175--186},
  publisher = {Springer Nature Switzerland},
  year = {2023},
  doi = {10.1007/978-3-031-43513-3_10},
}

@inproceedings{leandojo,
  author = {Yang, Kaiyu and Swope, Aidan and Gu, Alex and Chalamala, Rahul and Song, Peiyang and Yu, Shixing and Godil, Saad and Prenger, Ryan J and Anandkumar, Animashree},
  booktitle = {Advances in Neural Information Processing Systems},
  doi = {10.52202/075280-0944},
  editor = {A. Oh and T. Naumann and A. Globerson and K. Saenko and M. Hardt and S. Levine},
  pages = {21573--21612},
  publisher = {Curran Associates, Inc.},
  title = {{LeanDojo: Theorem Proving with Retrieval-Augmented Language Models}},
  volume = {36},
  year = {2023},
}

@inproceedings{copilot,
  author = {Song, Peiyang and Yang, Kaiyu and Anandkumar, Anima},
  title = {{Lean Copilot: Large Language Models as Copilots for Theorem Proving in Lean}},
  booktitle = {Proceedings of the International Conference on Neuro-symbolic Systems},
  editor = {Pappas, George and Ravikumar, Pradeep and Seshia, Sanjit A.},
  series = {Proceedings of Machine Learning Research},
  volume = {288},
  pages = {144--169},
  publisher = {PMLR},
  year = {2025},
  url = {https://proceedings.mlr.press/v288/song25a.html},
}

@misc{learngraph,
  title = {{Combining Textual and Structural Information for Premise Selection in Lean}},
  author = {Job Petrov{\v c}i{\v c} and Narvaez Denis, David Eliecer and Ljup{\v c}o Todorovski},
  year = {2025},
  eprint = {2510.23637v2},
  archivePrefix = {arXiv},
  primaryClass = {cs.LG},
  url = {https://arxiv.org/abs/2510.23637v2},
  howpublished = {arXiv:2510.23637v2},
}

@misc{daps,
  title = {{DAPS: Dependency-Aware Premise Selection for LLM Theorem Proving}},
  author = {Zixuan Chen and Wenyuan Jiang and Junling Wang and Mrinmaya Sachan and Yinya Huang},
  year = {2026},
  eprint = {2610.41536v3},
  archivePrefix = {arXiv},
  primaryClass = {cs.LO},
  url = {https://arxiv.org/abs/2610.41536v3},
  howpublished = {arXiv:2610.41536v3},
}

@inproceedings{lightman,
  author = {Lightman, Hunter and Kosaraju, Vineet and Burda, Yuri and Edwards, Harrison and Baker, Bowen and Lee, Teddy and Leike, Jan and Schulman, John and Sutskever, Ilya and Cobbe, Karl},
  booktitle = {International Conference on Learning Representations},
  editor = {B. Kim and Y. Yue and S. Chaudhuri and K. Fragkiadaki and M. Khan and Y. Sun},
  pages = {39578--39601},
  title = {{Let's Verify Step by Step}},
  url = {https://proceedings.iclr.cc/paper_files/paper/2024/file/aca97732e30bcf1303bc22ac3924fd16-Paper-Conference.pdf},
  year = {2024},
}

@inproceedings{progress,
  author = {Setlur, Amrith and Nagpal, Chirag and Fisch, Adam and Geng, Xinyang and Eisenstein, Jacob and Agarwal, Rishabh and Agarwal, Alekh and Berant, Jonathan and Kumar, Aviral},
  booktitle = {International Conference on Learning Representations},
  editor = {Y. Yue and A. Garg and N. Peng and F. Sha and R. Yu},
  pages = {60808--60838},
  title = {{Rewarding Progress: Scaling Automated Process Verifiers for LLM Reasoning}},
  url = {https://proceedings.iclr.cc/paper_files/paper/2025/file/98711dea460bdefe0e651ca23ec98ba2-Paper-Conference.pdf},
  year = {2025},
}

@inproceedings{leanprocess,
  author = {Kim, Minsu and Yun, Se-Young},
  booktitle = {International Conference on Learning Representations},
  editor = {C. Vondrick and B. Hariharan and C. Raffel and L. Pinto and D. Yang and A. Faust},
  pages = {51948--51975},
  title = {{Process-Verified Reinforcement Learning for Theorem Proving via Lean}},
  url = {https://proceedings.iclr.cc/paper_files/paper/2026/file/554a5982e26d0129f4038ad7a68fb3aa-Paper-Conference.pdf},
  year = {2026},
}

@misc{formal,
  title = {{FormalRewardBench: A Benchmark for Formal Theorem Proving Reward Models}},
  author = {Zeynel A. Ulu{\c s}an and Burak S. Akbudak and Can S. Erer and G{\"o}zde G{\"u}l {\c S}ahin},
  year = {2026},
  eprint = {2605.10141v1},
  archivePrefix = {arXiv},
  primaryClass = {cs.AI},
  url = {https://arxiv.org/abs/2605.10141v1},
  howpublished = {arXiv:2605.10141v1},
}

@article{bm25,
  author = {Robertson, Stephen and Zaragoza, Hugo},
  title = {{The Probabilistic Relevance Framework: BM25 and Beyond}},
  journal = {Foundations and Trends in Information Retrieval},
  volume = {4},
  number = {1--2},
  pages = {1--174},
  year = {2009},
  doi = {10.1561/1500000019},
}
\endgroup
\end{document}